\documentclass[11pt,a4paper]{article}
\usepackage[T1]{fontenc}
\usepackage[utf8]{inputenc}
\usepackage[english]{babel}
\usepackage{amsmath}
\usepackage{graphicx}
\usepackage[hidelinks]{hyperref}
\date{}
\newcommand{\actions}{40\,000}
\newcommand{\before}[2]{#1 \prec #2}
\newcommand{\contents}{4}
\newcommand{\cyclic}{5.2}
\newcommand{\headings}{3}
\newcommand{\ideas}{58}
\newcommand{\kinds}{\inteval{\headings+\contents}}
\newcommand{\model}{\texttt{gemma4:12b}}
\newcommand{\movesrefused}{47}
\newcommand{\pos}[1]{\mathrm{pos}(#1)}
\newcommand{\program}{LogicalCompose}
\title{LogicalCompose: From a Graph of Ideas to an Article}
\author{Marco Falda\\ Department of Neuroscience\\ University of Padova\\ email: marco.falda@unipd.it}
\begin{document}
\maketitle

\begin{abstract}
% [node 18] Abstract

% [node 33] Problem
\textbf{Problem:} The ideas of a scientific article form a network of logical dependencies and looser relations, whereas the finished text is strictly linear. As the text is drafted and rearranged, conventional editors do nothing to ensure that its linear order respects those dependencies.

% [node 34] Program
\textbf{Program:} \program{} is a \LaTeX{} editor in which the author represents this network as a directed graph and writes the prose of each idea. Solid arrows encode binding precedence constraints, whereas dotted arrows indicate non-binding conceptual relations. The graph and the linear text remain synchronized, and any edit that would place an idea before a prerequisite is rejected.

% [node 35] Results
\textbf{Results:} Across \actions{} randomized operations on synthetic articles, the precedence invariant was never violated and no valid operation was erroneously rejected. No user study has yet been conducted, so we make no claim regarding writing effectiveness. This article was authored in \program{}, which generated its \LaTeX{} source; both the software and the full conceptual graph and dependency structure of this manuscript (its native \texttt{.lcp} project file) are publicly available at \url{https://github.com/mfalda/LogicalCompose}.

\providecommand\keywordsname{Keywords}%
\par\medskip\noindent\textbf{\keywordsname:} scientific writing, \LaTeX{}, directed graphs, topological sorting, writing tools\par
\end{abstract}

% [node 1] Introduction
\section{Introduction}

% [node 2] From a network to a line
The ideas underlying a scientific article are interconnected in non-linear ways, whereas the resulting text must be presented as a linear sequence. Linearizing a network of ideas is a long-standing problem in writing environments \cite{smith1987,sharples1994}, and recent tools maintain a visual representation alongside the prose \cite{zhang2023,treewriter2026,logictree2026}. In these systems, the linear order is chosen either manually by the author or heuristically by an algorithm. To the best of our knowledge, none enforces author-defined precedence constraints by rejecting orderings that place an idea before one of its prerequisites.

% [node 39] What this article adds
This article introduces \program{}, a writing environment in which the linear order of the text is guaranteed to satisfy every binding dependency declared by the author. We make three contributions: (i)~a document model with two arrow types, distinguishing binding precedence constraints from non-binding associative links; (ii)~an implementation in which the dependency graph and the \LaTeX{} manuscript act as synchronized, bidirectionally editable views of that model; and (iii)~an automated property-based verification on synthetic articles confirming that no editing operation violates the precedence invariant.

% [node 19] Plan of the article
The remainder of the article is organized as follows. Section~\ref{sec:related-work} reviews related writing environments. Section~\ref{sec:method} formalizes the precedence model and establishes when a valid linear order exists, and Section~\ref{sec:the-program} describes the design and features of \program{}. Section~\ref{sec:evaluation} evaluates invariant preservation, reordering latency, and the reliability of optional local language-model assistance. Section~\ref{sec:comparison} compares \program{} against five existing systems, and Section~\ref{sec:limits} discusses current limitations.

% [node 40] Related work
\section{Related work}
\label{sec:related-work}

% [node 41] Networks of notes
The Writing Environment (WE) \cite{smith1987} assigns a distinct mode to each stage of authoring. Ideas are first linked freely in a network and then copied into a tree where each node occupies a single position; the linear text is obtained by traversing that tree from top to bottom, cutting any cyclic or crossing links.

The Writer's Assistant converts a network of notes into a linear text automatically. Sharples et~al.\ \cite{sharples1994} compared two traversal algorithms guided by priorities based on link type, allowing cycles and letting the writer anchor notes to fixed positions in the document structure. In an initial experiment, best-first search performed better; in a second study on networks built by the participants, the difference between algorithms was not statistically significant, and manual ordering outperformed both. Crucially, link priorities act as soft preferences that guide linearization rather than hard constraints that forbid invalid orderings.

% [node 42] Trees beside the text
VISAR \cite{zhang2023} displays a hierarchical argument tree alongside the text and uses a language model to prototype drafts from it; its authors explicitly note non-tree structures, such as directed graphs, as future work. TreeWriter \cite{treewriter2026} likewise represents the document as a mutable outline tree and linearizes the prose in tree order. LogicTree \cite{logictree2026} is closest to our approach: integrated into an online \LaTeX{} editor, it augments a hierarchical object tree with typed rhetorical relations between claims, evidence, and other argument components, using a language model to suggest relations and flag argumentative issues. Even there, however, the linear order is determined by the tree rather than enforced by the relations.

In Visual Story-Writing \cite{masson2025}, the author revises a narrative by manipulating character graphs, spatial maps, and event timelines. Those visual representations model the content of the story rather than logical reading prerequisites between textual units.

% [node 43] Ordering by constraints
Formulating text ordering as a constraint-satisfaction problem is not new either. Prabhumoye et~al.~\cite{prabhumoye2020} predict pairwise precedence relations between sentences and reconstruct a global sequence via topological sorting. Whereas their objective is to recover the original order of an existing text, in \program{} the precedence constraints are authored explicitly and maintained continuously as the manuscript evolves.

% [node 44] Room for a third choice
Between an unconstrained network whose links serve only as advisory hints and a strict tree in which every position is rigidly fixed lies a middle ground: a graph in which the author specifies exactly which relations constrain the reading order while remaining free to rearrange everything else. We did not identify an existing writing tool that offers this mechanism, although our literature search was not systematic.

% [node 3] Method
\section{Method}
\label{sec:method}

% [node 4] Definition of precedence
Each idea corresponds to a node in a directed graph. We write $\before{A}{B}$ whenever idea $B$ depends on material introduced in $A$, represented visually by a solid arrow from $A$ to $B$. A valid linear text order is a permutation of all ideas such that
\begin{equation}\label{eq:order}
\before{A}{B} \;\Rightarrow\; \pos{A} < \pos{B},
\end{equation}
where $\pos{A}$ denotes the index of idea $A$ in the linear sequence. The characteristic function of the solid arrows is
% [node 17] Characteristic function
\begin{equation}\label{eq:characteristic-function}
\chi(A,B) = \left\{\begin{array}{ll}
1 & \text{if a solid arrow goes from $A$ to $B$,}\\
0 & \text{otherwise.}
\end{array}\right.
\end{equation}

\begin{figure}[htbp]
\centering
\setlength{\unitlength}{1mm}
\begin{picture}(96,14)
\put(0,2){\framebox(20,9){$A$}}
\put(38,2){\framebox(20,9){$B$}}
\put(76,2){\framebox(20,9){$C$}}
\put(20,6.5){\vector(1,0){18}}
\put(29,8){\makebox(0,0)[b]{\scriptsize defines}}
\multiput(76,6.5)(-2,0){8}{\line(-1,0){1}}
\put(60,6.5){\vector(-1,0){2}}
\put(67,8){\makebox(0,0)[b]{\scriptsize supports}}
\end{picture}
\caption{A solid arrow constrains the linear order, whereas a dotted arrow denotes a non-binding relation (drawn in \LaTeX{})}
\label{fig:arrows}
\end{figure}
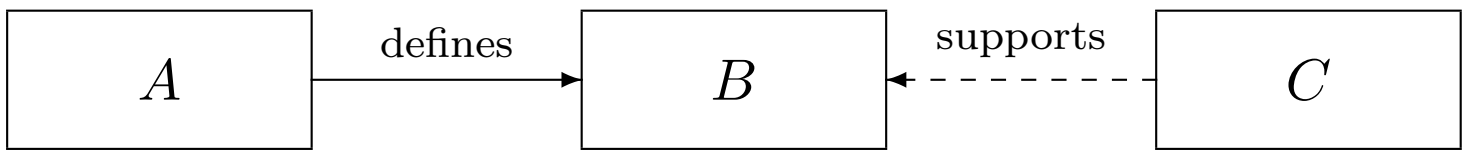

% [node 5] Two kinds of arrow
Not every conceptual relation constrains the reading order. In Figure~\ref{fig:arrows}, $A$ must precede $B$, whereas $C$ may appear at any position. Both arrow types accept semantic labels naming the relation, such as \emph{defines} or \emph{supports}. Labels are configured in direct--inverse pairs so that each arrow reads naturally from either endpoint: if $A$ \emph{supports} $B$, then $B$ is \emph{supported by} $A$. The graph displays the direct label from source to target, whereas the text of $B$ records the inverse label referencing its source. Each arrow may also carry a private rationale note explaining why the relation exists; this annotation is never exported to the manuscript.

% [node 14] A solid arrow constrains the linear order, whereas a dotted arrow denotes a non-binding relation (drawn in \LaTeX{})

% [node 6] When an order exists
A linear order satisfying \eqref{eq:order} exists if and only if the subgraph of solid arrows is acyclic (a directed acyclic graph, DAG), in which case Kahn's topological sorting algorithm \cite{kahn1962} constructs one. Accordingly, \program{} rejects any solid arrow that would introduce a cycle.

Using \eqref{eq:characteristic-function} and the fact that positions are distinct, condition \eqref{eq:order} can be written equivalently as
$$\chi(A,B)\,\bigl(\pos{B}-\pos{A}\bigr) \ge 0 \quad\text{for all $A$ and $B$.}$$

% [node 20] Which order is chosen
A partial order generally admits multiple valid linearizations. \program{} resolves this ambiguity deterministically using vertical screen position: at each step, among all unplaced ideas whose solid-arrow predecessors have already been placed, the highest node in the canvas comes next. Storyspace similarly derived text order from spatial placement, as noted by Sharples et~al.~\cite{sharples1994}, but without binding precedence arrows. The author modifies the order either by repositioning a node in the graph or by dragging a paragraph in the text panel; any move that violates a solid arrow is reverted and the conflicting arrow is highlighted in red.

% [node 45] Why the order never breaks
Condition \eqref{eq:order} holds trivially in an empty document and is preserved by induction across all editing operations. A node or paragraph move is committed only if the resulting order satisfies \eqref{eq:order}. A new solid arrow is accepted only if the solid-arrow subgraph remains acyclic; if its endpoints currently appear in reverse order, the nodes are automatically repositioned according to the topological order described above. Deleting a node or an arrow only relaxes constraints, and inserting an isolated idea adds none. Thus the invariant is maintained by construction at the model level; whether the implementation faithfully upholds it is tested empirically in Section~\ref{sec:evaluation}.

% [node 7] The program
\section{The program}
\label{sec:the-program}

% [node 21] Graph and text
\subsection{Graph and text}

% [node 8] Implementation
\program{} is implemented in SWI-Prolog \cite{wielemaker2012} using its native XPCE graphical toolkit. Its automatic layout is intentionally simpler than general-purpose layered graph-drawing algorithms such as that of Gansner et~al.~\cite{gansner1993}: each idea occupies a dedicated row matching its linear text position and a column determined by its category among the \kinds{} idea types.

\begin{figure}[htbp]
\centering
\includegraphics[width=0.95\linewidth]{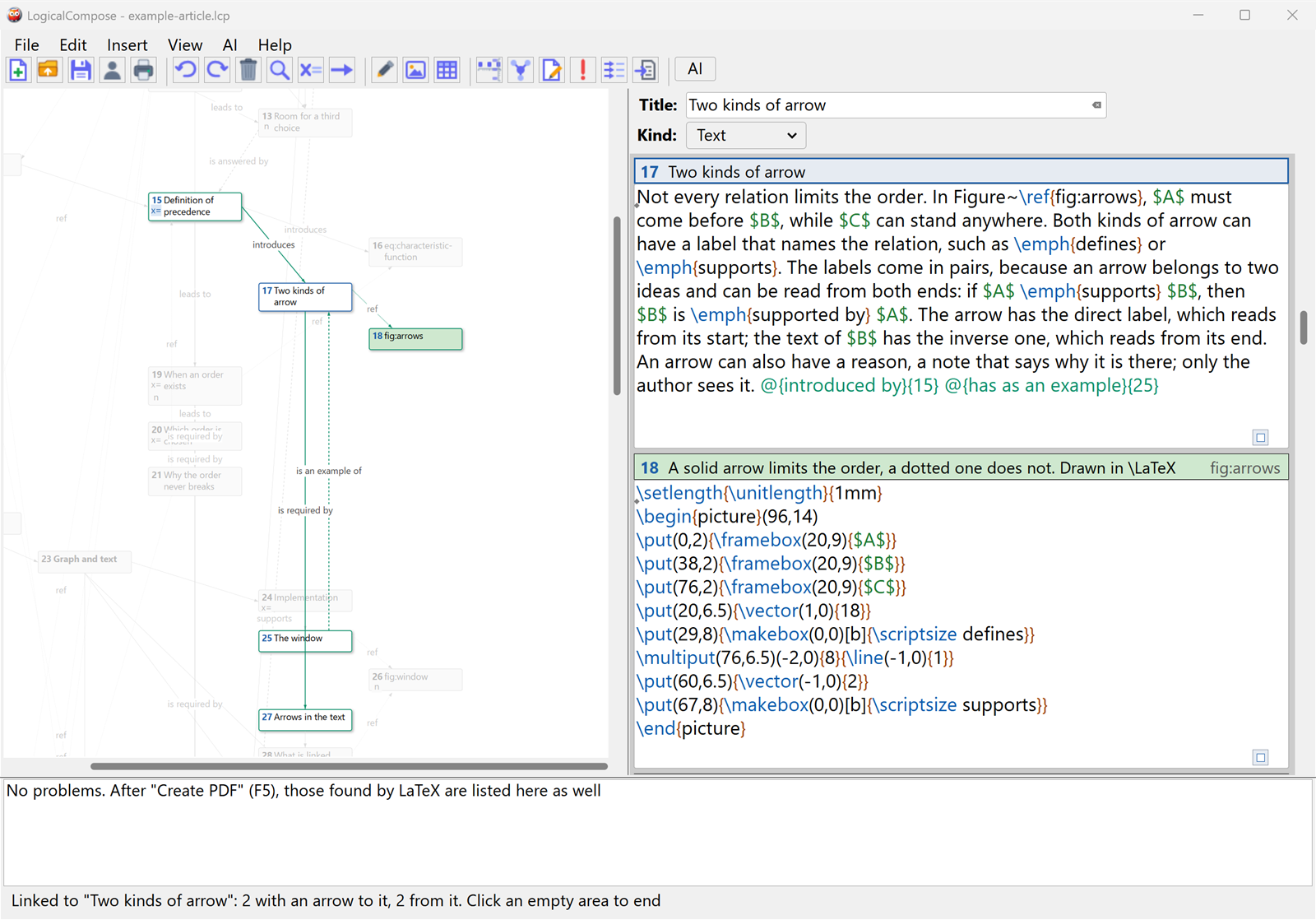}
\caption{The LogicalCompose interface displaying the present article}
\label{fig:window}
\end{figure}

% [node 9] The window
Figure~\ref{fig:window} shows the main interface displaying the present manuscript. The left pane presents the dependency graph (here focusing on a single idea and its immediate neighborhood), while the right pane stacks one \LaTeX{} text box per idea in linear document order. These boxes can also be toggled to display rendered \LaTeX{} previews in place.

% [node 15] The LogicalCompose interface displaying the present article

% [node 37] Arrows in the text
Arrows can be authored either graphically in the canvas or textually inside the target idea. Writing \texttt{@\{supported by\}\{4\}} in the text of $B$ declares that $B$ is supported by idea~4, corresponding to a \emph{supports} arrow from idea~4 to $B$ in the graph. Typing \texttt{@} triggers sequential autocompletion lists for inverse relation labels and target ideas.

The inline code and the graphical arrow are synchronized representations of a single underlying relation. Typing a valid code creates the arrow; drawing an arrow appends its code to the target text; deleting either removes both. Because the numeric identifier reflects an idea's current linear position rather than an internal ID, \program{} updates all inline numbers automatically whenever the order changes. A code representing an inadmissible arrow (for example, one that would close a cycle) is retained in the text and flagged with a warning rather than silently discarded. Inline codes are stripped upon export, and every arrow in the present manuscript is represented in this form.

% [node 38] What is linked
In large manuscripts, visually tracing the dependencies of a single idea becomes difficult. Double-clicking a node scrolls its text box to the top and highlights all ideas connected to it by an arrow or cross-reference while dimming the remainder of the graph (Figure~\ref{fig:window}). Preceding highlighted nodes indicate prerequisites on which the idea depends; subsequent ones identify downstream passages to revisit if it changes. Only direct one-hop links are highlighted, because transitive closure in a connected article would quickly encompass most of the graph.

% [node 22] Kinds of ideas
The model defines \kinds{} idea types: \headings{} structural headings (abstract, section, and subsection) and \contents{} content units (text, figure, table, and equation). For figures and tables, the node title serves as the caption, and its \LaTeX{} \texttt{\textbackslash label} is derived automatically from the title, tracking title edits until the label is first referenced elsewhere and remaining fixed thereafter.

% [node 36] Variables
Any recurring number, name, or mathematical notation can be defined once as a project variable (exported as a \LaTeX{} macro) and reused across ideas. In this article, the software name, the counts of idea types, and the notations $\before{A}{B}$ and $\pos{A}$ are defined as variables so that updates propagate from a single definition. Variable values may also be computed programmatically via R or Python snippets executed on demand when data change; the two percentages reported in Section~\ref{sec:evaluation} are generated in this manner, while their cached values are stored in the project file so the manuscript still compiles without R or Python installed.

Because variables are definitions rather than rhetorical ideas, they do not appear as graph nodes. Instead, any node referencing one or more variables displays an \emph{x=} badge that previews current values on hover and opens the definitions dialog on click, allowing the author to see at a glance which ideas are affected by a value change.

% [node 46] Notes and blueprints
Each idea may carry a private note excluded from exported output, recording intended points, open doubts, or tasks to complete before submission. New manuscripts can be initialized from structural blueprints containing standard section headings, editable dependency arrows, and guiding questions stored inside the notes. Two blueprints are bundled: one for an empirical IMRaD study and one for a method or system paper in computer science.

% [node 23] Checks while writing
\subsection{Checks while writing}

% [node 24] Transitions
Reordering ideas can leave a paragraph following a different predecessor than the one for which it was written. \program{} highlights any paragraph whose preceding neighbor has changed, retaining the indicator until the author marks the transition as reviewed or restores the original predecessor.

% [node 25] Errors and warnings
A diagnostic panel along the bottom of the window aggregates issues dynamically during editing---undefined labels, unknown citation keys, and invalid inline arrow codes---and incorporates \LaTeX{} and Bib\TeX{} errors and warnings upon PDF compilation. Selecting any entry navigates directly to the corresponding text box.

% [node 26] Output
\subsection{Output}

% [node 27] What it writes
Projects export to standard \LaTeX{} and compile to PDF with Bib\TeX{} bibliography support. Bidirectional navigation between the integrated PDF viewer and the corresponding idea text box is provided via Sync\TeX{} \cite{laurens2008}. A project can also be bundled with its bibliography and figures into a self-contained ZIP archive, and the conceptual graph can be exported as RDF Turtle \cite{turtle2014}, with each arrow label serving as a predicate.

% [node 28] Proposals of a language model
\subsection{Proposals of a language model}

% [node 29] What a model may do
Optionally, the author may invoke a language model, typically running locally via Ollama so that manuscript text does not leave the machine. At the level of a single idea, the model can generate guiding questions and incomplete sentence openings to overcome writer's block, suggest discussion points, raise counterarguments and logical weaknesses, search reference abstracts for supporting evidence, rewrite a selected passage, or revise the opening sentence after a transition change. Across the full manuscript, it can flag potential gaps and undefined abbreviations, infer the central claim perceived by a reader, draft an abstract or conclusions, and propose rationale notes for arrows.

% [node 47] What is checked in an answer
All model outputs are treated strictly as provisional proposals: they appear shaded in gray and are excluded from \LaTeX{}, PDF, and RDF exports until explicitly accepted by the author. \program{} applies deterministic structural checks to these outputs before presenting them: quoted passages are verified verbatim against the cited abstract or idea text and rejected if absent, expansions of abbreviations must occur in the manuscript, and any novel numbers or citations introduced by a draft are surfaced explicitly. Assessing semantic correctness remains the author's responsibility.

% [node 48] Evaluation
\section{Evaluation}
\label{sec:evaluation}

% [node 49] Random articles and random actions
Our evaluation addresses three questions: whether the implementation enforces the invariant defined in Section~\ref{sec:method}, how reordering latency scales with document size, and what value a small local language model provides. To answer the first question, we generated 200 synthetic articles---each comprising 40 ideas and 40 solid arrows---and applied 200 randomized editing operations per article (\actions{} operations in total): graph node moves (35\%), text paragraph moves (35\%), solid-arrow insertions (15\%), arrow removals (10\%), and idea replacements (5\%). After every operation, an independent oracle sharing no code with the ordering engine scanned the linear text for backward solid arrows and verified consistency between text order and node vertical positions. The oracle also audited every acceptance and rejection: a rejection was classified as erroneous if the operation would neither break a precedence constraint nor introduce a cycle, and an acceptance as erroneous if it would.

% [node 50] The order is kept
Across all \actions{} operations, no solid arrow ever pointed backward, the graph and text views never diverged, and Table~\ref{tbl:random-actions-refusals-and} records zero false rejections and zero false acceptances. Of the 5\,861 attempted solid-arrow insertions, \cyclic\% (302) were rejected because they would have closed a cycle, and another 133 corresponded to arrows already present. The remaining 3\,993 arrow removals and 1\,953 idea replacements are unconditionally admissible; in 128 additional cases, a sampled self-loop was ignored as a no-op.

Nearly half of the randomized moves (\movesrefused\%) would have violated a precedence arrow. Although this figure does not reflect real authoring behavior---since writers do not rearrange paragraphs randomly---it illustrates that, at a density of one binding constraint per idea, unconstrained reordering frequently breaks logical dependencies.

% [node 51] Randomized editing operations, rejections, and oracle-detected errors
\begin{table}[htbp]
\centering
\caption{Randomized editing operations, rejections, and oracle-detected errors}
\label{tbl:random-actions-refusals-and}
\smallskip
{\small\begin{tabular}{@{}lrrrr@{}}
\hline
Operation & Attempts & Rejected & False rejections & False acceptances \\
\hline
Move in the graph & 13\,923 & 6\,084 & 0 & 0 \\
Move in the text & 14\,142 & 7\,157 & 0 & 0 \\
New solid arrow & 5\,861 & 302 & 0 & 0 \\
\hline
\end{tabular}}
\end{table}

% [node 52] Speed
Table~\ref{tbl:time-of-a-move} reports the computation time required to recompute the linear order after a text move, measured across 100 synthetic articles per size with one solid arrow per idea. Latency scales roughly quadratically with the number of ideas. For comparison, this manuscript contains \ideas{} ideas; even at 400 ideas, recomputing an order takes well under a tenth of a second (excluding GUI redrawing). Measurements were conducted with SWI-Prolog~11.0.4 on Windows using an Intel Core i9-9900 processor.

% [node 53] Reordering latency for a text move (excluding GUI redraw)
\begin{table}[htbp]
\centering
\caption{Reordering latency for a text move (excluding GUI redraw)}
\label{tbl:time-of-a-move}
\smallskip
\begin{tabular}{rrr}
\hline
Ideas & Median (ms) & 95th percentile (ms) \\
\hline
50 & 1.0 & 1.3 \\
100 & 3.6 & 4.4 \\
200 & 12.4 & 16.9 \\
400 & 45.9 & 60.2 \\
\hline
\end{tabular}
\end{table}

% [node 54] What a small model finds
The review commands that inspect the entire manuscript were evaluated locally using Ollama 0.40.26 with \model{} across three short articles, run five times each. We injected deliberate, overt defects: an undefined abbreviation, an unanswered research question from the introduction, and omitted limitations. All 45 injected defects were detected, with no false alarms on the intact control versions. The model also consistently identified introductions that failed to state the central claim and detected an off-topic idea, though in 5 of 45 runs it erroneously recommended removing a necessary idea. Because these defects were conspicuous and the prompts had been tuned on two of the three test articles, these figures represent an optimistic upper bound rather than expected accuracy in practice.

Crucially, the language model is unreliable at auditing dependency arrows. On a manuscript of 54 ideas, it questioned 0 of 24 valid arrows, but flagged only 2 of 12 reversed arrows and 3 of 12 spurious arrows between unrelated ideas. Consequently, enforcement of the precedence invariant never relies on a language model.

% [node 10] Comparison
\section{Comparison}
\label{sec:comparison}

% [node 11] What changes
Table~\ref{tab:tools} compares \program{} with the five writing environments reviewed in Section~\ref{sec:related-work}. This comparison relies solely on the published descriptions of those systems, as we did not execute them directly; an undocumented ordering constraint could therefore exist. The comparison is also asymmetric in its empirical evidence: most of the cited papers include user studies, whereas the present work does not.

% [node 16] Comparison of six writing environments mapping idea structures to linear text
\begin{table}[htbp]
\centering
\caption{Comparison of six writing environments mapping idea structures to linear text}
\label{tab:tools}
\smallskip
{\small\setlength{\tabcolsep}{4pt}\begin{tabular}{@{}llll@{}}
\hline
System & Structure & Ordering mechanism & Language model \\
\hline
WE \cite{smith1987} & network, then tree & tree position & none \\
Writer's Assistant \cite{sharples1994} & network & link priorities & none \\
VISAR \cite{zhang2023} & tree & tree position & plans and drafts \\
TreeWriter \cite{treewriter2026} & tree & tree position & proposes edits \\
LogicTree \cite{logictree2026} & tree, relations & tree position & writes, reviews \\
\program{} & network & position and arrows & optional \\
\hline
\end{tabular}}
\end{table}

% [node 12] Limitations
\section{Limitations}
\label{sec:limits}

% [node 13] What the order does not guarantee
Structural validity does not guarantee readable prose. Because dependency arrows are authored manually, \program{} cannot detect omitted or erroneous constraints. Likewise, transition markers indicate which boundaries require editorial attention, not how to restore rhetorical flow.

% [node 30] What is missing
The primary limitation of this work is the absence of a user study: whether enforcing precedence constraints improves actual writing quality or author productivity remains an open empirical question. Our evaluation verifies that the software upholds its specification, not that the specification is always ergonomically optimal; strict refusal of invalid moves can also create friction during exploratory drafting, and nearly half of randomized moves were rejected. Furthermore, although the verification oracle in Section~\ref{sec:evaluation} shares no code with the ordering engine, both were developed with the same language model and could in principle share conceptual blind spots. From a software standpoint, \program{} has thus far been tested on a single Windows machine, bibliography processing supports Bib\TeX{} rather than BibLaTeX, autosave is not yet implemented, and deleting an intermediate node removes the transitive precedence paths passing through it.

% [node 31] Conclusions
\section{Conclusions}

% [node 32] Synthesis
This article presented \program{}, a \LaTeX{} writing environment built around a simple structural premise: distinguishing binding precedence arrows from non-binding associative arrows suffices to preserve the logical structure of a manuscript throughout iterative reorganization. By enforcing acyclicity on solid arrows, deriving a deterministic linearization from vertical node placement, and keeping the dependency graph and the linear prose bidirectionally synchronized, the editor ensures that no move or arrow insertion violates a declared prerequisite. Complementary checks---including transition markers for paragraphs whose predecessor has changed, live label and citation diagnostics, and reusable or programmatically computed variables---help the author repair local flow whenever the global order shifts.

Automated verification with an independent oracle across \actions{} randomized operations on synthetic articles recorded zero invariant violations, zero false rejections, and zero false acceptances, while illustrating that nearly half of unconstrained moves (\movesrefused\%) would have broken a dependency. Reordering latency remains interactive even for large documents, at 45.9~ms median (60.2~ms at the 95th percentile) for 400 ideas. Small local language models (\model{}) can offer useful provisional suggestions and flag overt global omissions, but proved unreliable at auditing dependency arrows, reinforcing the decision to keep order enforcement strictly deterministic.

% [node 58] Future work
Structural validity alone does not guarantee readable prose, and the present evaluation establishes software correctness rather than writing benefit. Assessing whether enforcing author-defined precedence constraints improves drafting quality, reduces revision effort, or introduces undue friction in practice remains the primary open question and requires a controlled user study. On the engineering side, broader platform testing beyond Windows, autosave, and support for BibLaTeX remain practical next steps.

% [node 55] Availability and use of language models
\section{Availability and use of language models}

% [node 56] Availability
\program{} is released as free software under the GNU General Public License, version~3 only (\texttt{GPL-3.0-only}). The source code, the complete conceptual graph and dependency structure of this article in its native \texttt{.lcp} project format (inspectable directly in \program{}), and the seeded verification and benchmarking script from Section~\ref{sec:evaluation} are available at \url{https://github.com/mfalda/LogicalCompose}.

% [node 57] Use of language models
Most of the implementation of \program{}, its test suite, and substantial portions of this manuscript were drafted with Claude Opus~5.6 (Anthropic) at the author's direction. The author specified the system requirements, used the editor iteratively, identified defects, and made all final design and editorial decisions. Language-model assistance was also used during the literature search and to execute the evaluation scripts. The author takes full responsibility for all content in this article.

\bibliography{LogicalCompose}
\end{document}